%% file: AccepetedVersion.tex
\documentclass[10pt, conference, letterpaper]{ IEEEtran}
\IEEEoverridecommandlockouts

\usepackage{cite}

\usepackage[caption=false,font=footnotesize]{subfig}

\usepackage{tikz}
\usetikzlibrary{arrows.meta,positioning,calc,patterns,shapes.geometric}
\usepackage{bbm} 

\usepackage{algorithm}
\usepackage{algpseudocode}

\usepackage{amsmath,amssymb,amsfonts}
\usepackage{graphicx}
\usepackage{textcomp}
\usepackage{xcolor}
\usepackage{comment}
\usepackage{balance}
\usepackage[hidelinks]{hyperref}

\usepackage{enumitem}

\usepackage{booktabs}
\usepackage{multirow}
\usepackage{rotating}
\usepackage[table]{xcolor}

\def\BibTeX{{\rm B\kern-.05em{\sc i\kern-.025em b}\kern-.08em
    T\kern-.1667em\lower.7ex\hbox{E}\kern-.125emX}}
\begin{document}

\title{Predictive Fresnel-Aware Multi-Band Deployment for Sustainable UAV-Assisted Urban Networks
\thanks{This work was supported in part by the Horizon Europe iSEE-6G Project (Grant 101139291); KU Leuven PDM
(Grant PDMT1/26/014); FWO Senior Postdoctoral Fellowship
(Grant 12AFN26N); Spanish Ministry of Science, Innovation and Universities (Grant MICIU/AEI/10.13039/501100011033); and EU--NextGenerationEU/PRTR through the Ram\'on y Cajal Programme (Grant RYC2024-051003-1).}
}

\author{
\IEEEauthorblockN{
Abdul Saboor\IEEEauthorrefmark{1},
Zhuangzhuang Cui\IEEEauthorrefmark{1},
Evgenii Vinogradov\IEEEauthorrefmark{2},
Khaled M. Rabie\IEEEauthorrefmark{3},
Rizwan Ahmed\IEEEauthorrefmark{4},
and Sofie Pollin\IEEEauthorrefmark{1}
}
\IEEEauthorblockA{
\IEEEauthorrefmark{1}Department of Electrical Engineering (ESAT), KU Leuven, Leuven, Belgium\\
\IEEEauthorrefmark{2}NaNoNetworking Center in Catalonia (N3Cat), Universitat Polit\`{e}cnica de Catalunya, Barcelona, Spain\\
\IEEEauthorrefmark{3}Department of Computer Engineering and Center for Communication Systems and Sensing,\\
King Fahd University of Petroleum \& Minerals (KFUPM), Dhahran, Saudi Arabia\\
\IEEEauthorrefmark{4}National University of Sciences and Technology (NUST), Islamabad, Pakistan\\
Emails: \{firstname.lastname\}@kuleuven.be,
evgenii.vinogradov@upc.edu, k.rabie@ieee.org,
rizwan.ahmad@seecs.edu.pk
}
}


\maketitle

\begin{abstract}
Aerial Base Stations (ABSs) provide flexible urban coverage, but dispatching unnecessary platforms consumes substantial hovering and communication energy. We study predictive deployment that selects 3D ABS waypoints beforehand, keeping unused platforms grounded. Because channels from unoccupied waypoints are unobservable before deployment, the controller uses 3D urban geometry and user-location information to predict frequency-dependent Fresnel-aware link states. We propose Frequency-Aware Green Orchestration (FAGO), which jointly selects ABS waypoints, user associations, and serving bands under rate, power, per-band resource, and ABS serving capacity constraints. FAGO prioritizes users with limited alternatives, exploits multi-band resources, and penalizes additional ABS activation. Results show that geometry-only orchestration overestimates coverage by up to $20$ percentage points, while multi-band operation provides up to $30$ percentage points higher coverage than a Fresnel-aware single-band deployment at a $50$~Mbps per-user target rate. At a $30$~Mbps per-user rate, FAGO achieves full coverage using an average of $21.75$ and $25.25$ active ABSs out of $36$ candidates in urban and high-rise environments, respectively, while consuming up to $7\%$ less energy than the strongest comparable-coverage baseline. On reduced instances, FAGO matches the exact mixed-integer linear-program maximum coverage in all $461$ certified cases and is $215\times$--$959\times$ faster on average.

\end{abstract}

\vspace{-.5cm}
\section{Introduction}
Uncrewed Aerial Vehicle (UAV)-mounted Aerial Base Stations (ABSs) can restore, extend, or densify wireless coverage for vehicular, emergency, and temporary high-demand services \cite{11364158,11240183,wang2024unmanned}. The rapid deployment of an ABS in urban areas is attractive for various capacity-demanding Sixth-Generation (6G) services, such as vehicular networking, emergency backhauling, and network extension~\cite{11240183, wang2024unmanned, 11644459}. Before providing such a service, operators must decide how many ABSs to deploy and where to place them in 3D space. Dispatching too few platforms leaves coverage gaps, whereas deploying too many incurs unnecessary propulsion, hovering, and onboard communication energy~\cite{zeng2019energy}. This planning problem is particularly challenging in urban environments, where building blockage and carrier frequency strongly affect the coverage available from each candidate location.

A common approach in ABS networks is to classify Air-to-Ground (A2G) links as Line-of-Sight (LoS), meaning a direct geometric ray between the ABS and user is unobstructed \cite{11358777,10999533}. In practice, even if a link is geometrically unobstructed LoS, it may still be unreliable if any building intrudes into the Fresnel clearance region around the direct path~\cite{hmamouche2022fresnel}. Because the Fresnel-zone radius depends on wavelength, the same user--candidate path may be Fresnel-clear on one band and Fresnel-obstructed on another~\cite{pang2022geometry}. Relying solely on geometric visibility can yield optimistic LoS classifications: a geometrically clear link may require non-LoS (NLoS) propagation parameters after Fresnel evaluation, thereby increasing its power and resource demands or rendering it infeasible under the user Quality-of-Service (QoS) constraints.

This problem is amplified in multi-band UAV access networks. Low-frequency links offer wide-area coverage and lower path loss but have larger Fresnel-zone clearance requirements and limited bandwidth. Conversely, higher frequencies, such as millimeter-Wave (mmWave), offer more bandwidth but suffer from higher path loss and sensitivity to blockage. Hence, frequency selection influences deployment and user association, because changing bands alters link feasibility, resource consumption, and communication-power cost.

Despite this strong coupling, propagation modeling and network orchestration are usually treated separately in the literature. For example, most ABS placement methods aim to optimize coverage, received power, or energy using geometric LoS or frequency-independent path-loss models~\cite{alhourani2014optimal, zeng2017energy, wang2019coverage, mozaffari2015drone, datsko2024energy, alzenad2017placement, mozaffari2016deployment, sabzehali2022optimizing,romero2024aerial}. In contrast, Fresnel-aware studies focus almost exclusively on modeling individual links, failing to integrate these frequency-dependent propagation states into network-wide decisions like ABS activation, user association, and band selection~\cite{cui2023path, xing2024multi}. 


We address this gap by proposing Frequency-Aware Green Orchestration (FAGO), a predictive framework for sustainable multi-band ABS deployment. Before each service epoch, a ground controller uses a 3D urban map, admissible aerial waypoints, and estimated user locations and associated traffic demands to predict every user--candidate--band link. FAGO then selects the locations to occupy, initial user associations, and serving bands under rate, transmit-power, per-band resource, and ABS-capacity constraints while accounting for steady hovering and communication energy. Unselected ABSs remain grounded, while post-deployment association and link adaptation may subsequently be refined using measured channel information. Our main contributions are:

\begin{itemize}[
    label=\textcolor{blue!80!black}{\scriptsize$\blacktriangleright$},
    leftmargin=1.0em,
    itemsep=1pt,
    topsep=2pt,
    parsep=0pt,
    partopsep=0pt
]
    \item We develop a frequency-dependent geometric link-evaluation framework that distinguishes Fresnel-clear LoS from feasible NLoS operation for every user--candidate--band combination. Consequently, the same candidate ABS location can provide different connectivity and resource requirements across frequency bands.

    \item We formulate a predictive deployment problem that jointly optimizes active candidate locations, user associations, and serving bands under rate, power, band-resource, and ABS-capacity constraints, with energy as a secondary objective. This integrates frequency-dependent propagation into network deployment while keeping unselected ABSs grounded to save idle energy.
    
    \item We develop FAGO, a scalable coverage-first algorithm that groups users into feasible service sets, protects users with few alternative links, exploits multi-band diversity, and penalizes unnecessary ABS activation.

    \item We evaluate FAGO against multiple baselines in urban and high-rise environments using geometric-versus-Fresnel analysis, single-band performance, fixed deployment budgets, self-selected fleet sizes, and runtime analysis. On reduced instances, we compare FAGO with an exact Mixed-Integer Linear Programming (MILP) benchmark and verify that it recovers the exact maximum coverage in all certified cases.
\end{itemize}


Unlike prior work that treats propagation prediction and orchestration as sequential stages, our results in Section~\ref{sec4} show that link-state errors at unoccupied waypoints propagate into the deployment decision itself, rather than remaining confined to individual associations. To our knowledge, this has not been quantified in prior ABS placement literature. 

\section{Related Work}
\label{sec2}
While A2G modeling, ABS placement, user association, and energy efficiency have been widely studied, existing approaches do not translate predicted, frequency-dependent Fresnel states at unoccupied candidate waypoints into joint ABS activation, association, and band-selection decisions.


\noindent\textbf{A2G Propagation and Environmental Modeling:} A2G connectivity has been studied using statistical models, stochastic building models, geometric models, and site-specific ray tracing ~\cite{alhourani2014modeling,alhourani2020los,gapeyenko2021mmwave}. These approaches differ mainly in the level at which the surrounding environment and its blockage are represented. Statistical models are fast and use average values, while geometric and ray-tracing models offer higher accuracy at a greater computational cost. A widely used foundation is the  International Telecommunication Union (ITU)-based urban environments parameterization, which characterizes different urban environments through the built-area fraction, building density, and building-height distribution $(\alpha,\beta,\gamma)$~\cite{ITU}. These parameters have supported analytical and geometry-based A2G LoS and coverage models~\cite{alhourani2014modeling, SaboorPLoSOJCS}. We use the same ITU framework to generate reproducible urban and high-rise layouts, while retaining the 3D building geometry to evaluate deterministic link-level Fresnel clearance.

\noindent\textbf{Fresnel-aware A2G Modeling:} Geometric visibility alone does not guarantee propagation clearance, since a building may penetrate the first Fresnel zone without intersecting the direct ray. Fresnel-aware $P_{\mathrm{LoS}}$ models have captured this frequency-dependent effect in aerial communications \cite{hmamouche2022fresnel,cui2023path,xing2024multi}. However, such studies analyze individual-link reliability rather than using the resulting propagation states to drive network-wide deployment, association, and spectrum decisions.

\noindent\textbf{ABS Placement and Multi-band Association:} ABS placement and user association are widely studied for coverage, power, and energy optimization~\cite{alhourani2014optimal, zeng2017energy, wang2019coverage, mozaffari2015drone, datsko2024energy, alzenad2017placement, mozaffari2016deployment}. However, these approaches rely on frequency-independent LoS models. Similarly, multi-band aerial networks exploit sub-6~GHz and mmWave trade-offs \cite{yi2019mmwave,naqvi2018energy,catte2022cost}, but their band-selection decisions are primarily driven by bandwidth and path loss rather than by frequency-dependent Fresnel clearance. Consequently, the predicted link state used for placement and association does not account for frequency-dependent Fresnel obstruction.

\noindent\textbf{Energy-Aware Deployment and Research Gap:} Energy-aware UAV studies model propulsion and communication power \cite{zeng2019energy} and optimize coverage--energy trade-offs using analytical, heuristic, or population-based methods \cite{zhu2024multiobjective,ahmed2020energy}. 

Unlike conventional ABS placement, FAGO exploits frequency-dependent Fresnel clearance at unoccupied waypoints to jointly determine ABS activation, user association, and band selection. Its novelty lies in translating link-level propagation predictions into network-wide deployment and energy decisions before channel measurements become available at these waypoints.


\section{System Model}
\label{sec3}
We consider slow-timescale predictive deployment for a downlink UAV-assisted urban network. Before each service epoch, a ground controller uses admissible aerial locations, a 3D building map, the available fleet size, and user-location or traffic-demand information to predict every user--candidate--band link. It then selects the ABS locations to occupy and the initial user associations and serving bands. Selected ABSs remain stationary during the operating interval, whereas unselected platforms remain grounded. 
User mobility and unmodeled obstacles (e.g., trees and vehicles) may affect link predictions. Periodic re-orchestration using updated user locations and post-deployment channel measurements could mitigate these effects.

\subsection{Urban Environment and Candidate ABSs}
\begin{figure}[t]
    \centering
    \includegraphics[width=1\linewidth]{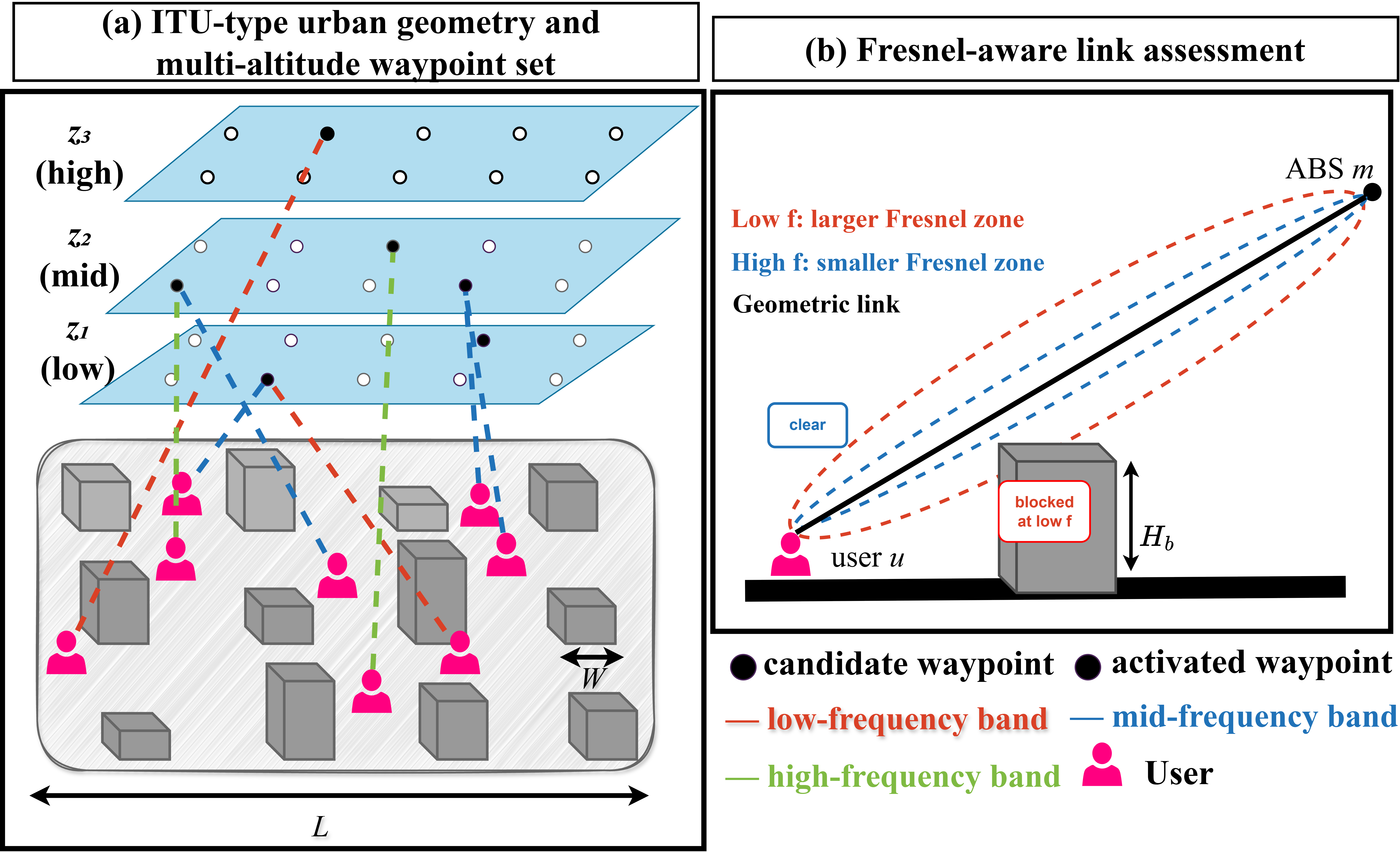}
   \caption{System overview: (a) ITU-based urban environment with multi-altitude candidate ABS waypoints; (b) geometric and Fresnel-aware link assessment.}
    \label{fig1}
\end{figure}

The service region $\mathcal{A}\subset\mathbb{R}^{2}$ is represented by an ITU-based Manhattan urban environment, as shown in Fig.~\ref{fig1}(a). We can generate different urban environments by tuning their built-up parameters $(\alpha,\beta,\gamma)$~\cite{ITU}. A recent study highlighted that, for fixed $(\alpha,\beta,\gamma)$, irregular variations in building size, shape, and placement cause only modest changes in the aggregate A2G $P_{\mathrm{LoS}}$~\cite{10978620}. We thus adopt a regular Manhattan building layout parameterized by ITU environmental statistics, retaining explicit 3D geometry for deterministic propagation evaluation.



For a square region/city of side length $L$, the number and width of buildings are $N_{\mathrm B}=\lfloor\beta(L/1000)^2\rceil$ and $W_{\mathrm B}=\sqrt{\alpha L^2/N_{\mathrm B}}$, while their heights are independently Rayleigh distributed according to $\gamma$~\cite{ITU}. Let $\mathcal B=\{(\mathcal B_i,H_i)\}_{i=1}^{N_{\mathrm B}}$ denote the building footprints and heights, and let $\mathcal A_{\mathrm o} =\mathcal A\setminus\bigcup_i\mathcal B_i$ be the outdoor streets region. Ground user $k\in\mathcal K$ is located at $\mathbf q_k=[x_k,y_k,h_{\mathrm U}]^T$ and is uniformly distributed over $\mathcal A_{\mathrm o}$.

Let $\mathcal{M}$ denote the finite set of admissible aerial deployment locations. Index $m$ refers to a candidate location and, if selected, the ABS deployed at that location. The candidate set occupies a horizontal grid $\mathcal{G}$ with spacing $\Delta_{\mathrm{ABS}}$ and a finite altitude set $\mathcal{H}$, as illustrated in Fig.~\ref{fig1}(a). The position of candidate location $m\in\mathcal{M}$ is $\mathbf{u}_{m}=[x_m,y_m,h_m]^{T}$, where $(x_m,y_m)\in\mathcal{G}$ and $h_m\in\mathcal{H}$. The grid simply discretizes the search space and is not required by FAGO. In practice, $\mathcal{M}$ may be generated from airspace restrictions, obstacle-clearance requirements, permitted loitering regions, and operator-defined safety constraints. Ground user locations are collision-free relative to buildings, whereas candidate ABS locations are placed above rooftops. Each selected ABS supports bands
$f\in\mathcal F$, with carrier frequency $f_f$ and bandwidth $B_f$, so each predicted connection is indexed by $(k,m,f)$.

\subsection{Geometric and Fresnel-Aware Link States}
For each user--ABS pair $(k,m)$, the 3D link distance is $d_{km} =  \left\| \mathbf{u}_{m} -\mathbf{q}_{k} \right\|_{2}$. Treating user and candidate locations as quasi-static during planning, the direct A2G path is evaluated spatially. Let $\xi\in[0,d_{km}]$ be the distance from user $k$ along the direct path toward ABS; the corresponding ray height is  $h_{km}^{\mathrm{ray}}(\xi)
    =
    h_{\mathrm{U}}
    +
    \frac{\xi}{d_{km}}
    \left(
        h_m-h_{\mathrm{U}}
    \right).$ We apply deterministic geometric ray casting over the explicit 3D building layout. Let $\mathcal I_{km}$ contain the buildings intersected by the horizontal projection of this path, and let $\mathcal S_{kmi}\subseteq[0,d_{km}]$ denote the path interval inside building $i$. The geometric-clearance margin is

\begin{equation}
\mu_{km}^{\mathrm G}
=
\min_{\substack{i\in\mathcal{I}_{km}\\
\xi\in\mathcal{S}_{kmi}}}
\left[h_{km}^{\mathrm{ray}}(\xi)-H_i\right],
\end{equation}
where $H_i$ is the height of building $i$. The link is geometrically LoS when $\delta_{km}^{\mathrm G}=\mathbbm{1}\{\mu_{km}^{\mathrm G}>0\}$. When $\mathcal I_{km}=\emptyset$ (no building intersects the propagation path), we set both the geometric and Fresnel clearance margins to $+\infty$.


For band $f$, the first-Fresnel-zone radius $r_{kmf}^{(1)}(\xi)$ and corresponding clearance margin $\mu_{kmf}^{\mathrm F}$ are~\cite{ITU-R_P526}
\begin{align}
r_{kmf}^{(1)}(\xi)
&=
\sqrt{\lambda_f
\frac{\xi(d_{km}-\xi)}{d_{km}}},
\qquad
\lambda_f=\frac{c}{f_f},
\label{eq:fresnel_radius}
\\
\mu_{kmf}^{\mathrm F}
&=
\min_{\substack{i\in\mathcal I_{km}\\
\xi\in\mathcal S_{kmi}}}
\left[
h_{km}^{\mathrm{ray}}(\xi)
-\kappa r_{kmf}^{(1)}(\xi)-H_i
\right].
\label{eq:fresnel_margin}
\end{align}

The Fresnel-clear indicator is $\delta_{kmf}^{\mathrm F}=\mathbbm 1\{\mu_{kmf}^{\mathrm F}>0\}$. Generally,
$\delta_{kmf}^{\mathrm F}\leq\delta_{km}^{\mathrm G}$ because geometric LoS is frequency independent, whereas Fresnel clearance varies with $\lambda_f$.

We construct both a geometric link table and a frequency-dependent Fresnel-aware link table. To avoid optimistic link predictions during deployment planning, we adopt a conservative two-state approximation that applies the NLoS path-loss model to Fresnel-obstructed links; such links remain eligible if their power, Signal-to-Noise Ratio (SNR), rate, and resource requirements are met.

\subsection{Channel, Feasibility, and Radio Resources}

We adopt the 3GPP aerial large-scale path-loss model
\cite{3gppABS}. Let $\chi_{kmf}\in\{0,1\}$ denote the link state, where $\chi_{kmf}=\delta_{km}^{\mathrm G}$ for geometric evaluation and
$\chi_{kmf}=\delta_{kmf}^{\mathrm F}$ for Fresnel-aware evaluation. The LoS, NLoS, and selected path losses are
\begin{align}
PL_{kmf}^{\mathrm L}
&=
28+22\log_{10}(d_{km})+20\log_{10}(f_f),
\nonumber\\
PL_{kmf}^{\mathrm N}
&=
-17.5
+20\log_{10}\!\left(\frac{40\pi f_f}{3}\right)
\nonumber\\
&\quad+
\left(46-7\log_{10}(h_m)\right)\log_{10}(d_{km}),
\nonumber\\
PL_{kmf}
&=
\chi_{kmf}PL_{kmf}^{\mathrm L}
+
(1-\chi_{kmf})PL_{kmf}^{\mathrm N},
\label{eq:selected_pathloss}
\end{align}
where $d_{km}$ and $h_m$ are in meters and $f_f$ is in GHz. Thus, $\chi_{kmf}=0$ applies the NLoS model rather than discarding the link. For an ABS transmit power $P_{kmf}^{\mathrm{tx}}$ in dBm, the received power is obtained from the standard link budget as
\begin{equation}
P_{kmf}^{\mathrm{rx}}
=
P_{kmf}^{\mathrm{tx}}
+G_{\mathrm t}+G_{\mathrm r}
-PL_{kmf},
\end{equation}
where $G_{\mathrm t}$ and $G_{\mathrm r}$ are the transmit and receive antenna gains in dBi.  The received SNR $\Gamma_{kmf}$ in dB and achievable rate $C_{kmf}$ in bit/s are calculated using
\begin{equation}
\Gamma_{kmf} = P_{kmf}^{\mathrm{rx}}-N_f, \hspace{0.3cm} C_{kmf} = B_f\log_2\!\left(1+10^{\Gamma_{kmf}/10}\right).
\label{snr_rate}
\end{equation}
The receiver-noise power on band $f$ is $N_f = N_0+10\log_{10}(B_f)$, where $N_0=-174$ dBm/Hz and $B_f$ is the bandwidth in Hz.

Each user $k$ requests a target rate $R_k^{\mathrm{req}}$. Setting $C_{kmf}=R_k^{\mathrm{req}}$ in \eqref{snr_rate} and solving for the required SNR gives
\begin{equation}
\Gamma_{kf}^{\mathrm{req}}
=
10\log_{10}
\left(
2^{R_k^{\mathrm{req}}/B_f}-1
\right),
\end{equation}
where $\Gamma_{kf}^{\mathrm{req}}$ is in dB. Combining this requirement with the link budget yields the minimum Radio Frequency (RF) transmit power in dBm
\begin{equation}
P_{kmf}^{\mathrm{req}}
=
N_f+\Gamma_{kf}^{\mathrm{req}}
-G_{\mathrm t}-G_{\mathrm r}
+PL_{kmf},
\end{equation}

Let $P_{\max}^{\mathrm{tx}}$ be the maximum per-band ABS transmit power. Evaluating the link budget at $P_{\max}^{\mathrm{tx}}$ gives the peak SNR and rate
\begin{align}
\Gamma_{kmf}^{\max}
&=
P_{\max}^{\mathrm{tx}}
+G_{\mathrm t}+G_{\mathrm r}
-PL_{kmf}-N_f,
\nonumber\\
C_{kmf}^{\max}
&=
B_f\log_2
\left(
1+10^{\Gamma_{kmf}^{\max}/10}
\right).
\label{eq:maximum_link_rate}
\end{align}

Under orthogonal time-frequency sharing, user $k$ consumes the normalized resource fraction $\rho_{kmf}
= \frac{R_k^{\mathrm{req}}}{C_{kmf}^{\max}}$, when served by ABS $m$ on band $f$. A candidate link is feasible when

\begin{equation}
a_{kmf}
=
\mathbbm{1}
\left\{
P_{kmf}^{\mathrm{req}}\leq P_{\max}^{\mathrm{tx}},
\;
\Gamma_{kmf}^{\max}\geq\Gamma_{\min}
\right\},
\label{eq:link_feasibility}
\end{equation}

where $a_{kmf} \in \{0,1\}$ indicates link feasibility and $\Gamma_{\min}$ is the minimum SNR for reliable service. The power constraint inherently guarantees $\rho_{kmf} \le 1$ ($C_{kmf}^{\max} \ge R_k^{\mathrm{req}}$). Each ABS--band pair has a total normalized resource budget of one, while each ABS serves up to $U_m^{\max}$ users. These aggregate constraints are formalized in Section~\ref{sec5}.


\subsection{ABS Power-Consumption Model}
Because each deployed ABS remains stationary during the considered service interval, we use the rotary-wing hovering-power model from~\cite{zeng2019energy}: $P_{\mathrm{hov}}=P_0+P_i$, where $P_0$ and $P_i$ are the blade-profile and induced hovering powers, respectively. Only selected waypoints are occupied by airborne ABSs; unselected platforms remain grounded and incur no hovering or onboard communication power. The fixed activation power is $P^{\mathrm{act}}=P_{\mathrm{hov}}+P_{\mathrm c}$, where $P_{\mathrm c}$ denotes the communication-circuitry and payload power. The ABS transmits to user $k$ at $P_{\max}^{\mathrm{tx}}$ during its allocated resource fraction $\rho_{kmf}$. Defining the maximum RF transmit power in watts as $p_{\max}^{\mathrm{tx}} = 10^{(P_{\max}^{\mathrm{tx}}-30)/10}$, the average communication supply power associated with link $(k,m,f)$ is
\begin{equation}
P_{kmf}^{\mathrm{comm}}
=
\frac{\rho_{kmf}p_{\max}^{\mathrm{tx}}}
{\eta_{\mathrm{PA}}},
\label{eq:communication_supply_power}
\end{equation}
where $\eta_{\mathrm{PA}}$ is the RF power-amplifier efficiency~\cite{Samorzewski_2023}. Thus,
$P_{kmf}^{\mathrm{req}}$ determines link feasibility, whereas $P_{kmf}^{\mathrm{comm}}$ represents the average supply power under the assumed full-power orthogonal-transmission model.

To isolate the energy impact of ABS activation and multi-band orchestration, we evaluate steady hovering and communication energy over interval $T$, excluding takeoff, transit, landing, ground standby, and charging. We assume orthogonal sharing within each ABS--band pair. To isolate the effect of predictive Fresnel-aware deployment and band selection, inter-ABS interference is not modeled; the results therefore represent a coordinated or interference-managed operating regime rather than unrestricted full-frequency reuse. The resulting pre-deployment link table contains the predicted propagation state, peak rate, required power, resource demand, and communication power for every $(k,m,f)$ combination.


\section{Impact of Fresnel Clearance on A2G Links}
\label{sec4}

A link is optimistically classified as LoS when $\delta_{km}^{\mathrm G}=1$ but $\delta_{kmf}^{\mathrm F}=0$, meaning a direct ray clears all buildings while some rooftops obstruct the Fresnel-clearance region (see Fig.~\ref{fig1}(b)). This section quantifies this geometric LoS overestimation and its impact on orchestration coverage decisions.


Since $\delta_{kmf}^{\mathrm F}\leq\delta_{km}^{\mathrm G}$, the non-negative Fresnel penalty $\Delta P_f(\theta) = P_{\mathrm{LoS}}^{\mathrm G}(\theta) - P_{\mathrm{LoS},f}^{\mathrm F}(\theta)$ equals the probability that a link at elevation angle $\theta$ is geometrically LoS but Fresnel-obstructed on band $f$. For this link-level analysis, we use $\kappa=0.6$, a user height of $1.5$~m, ABS altitudes from $100$ to $300$~m, and carrier frequencies of $0.7$, $3.5$, and $28$~GHz. Results are averaged over $80$ independent city realizations and azimuth angles from $0^{\circ}$ to $90^{\circ}$.

\begin{figure}[!t]
    \centering
    \subfloat[Urban]{
        \includegraphics[width=0.47\columnwidth]{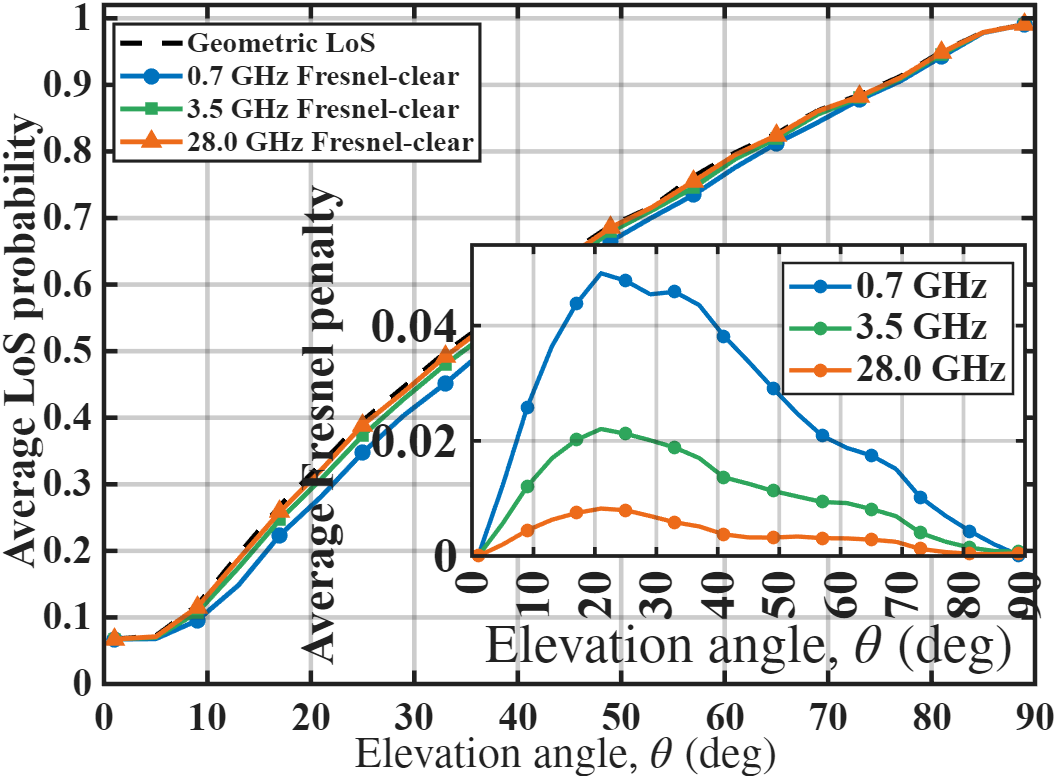}
        \label{fig:plos_urban}
    }
    \hfill
    \subfloat[High-rise]{
        \includegraphics[width=0.47\columnwidth]{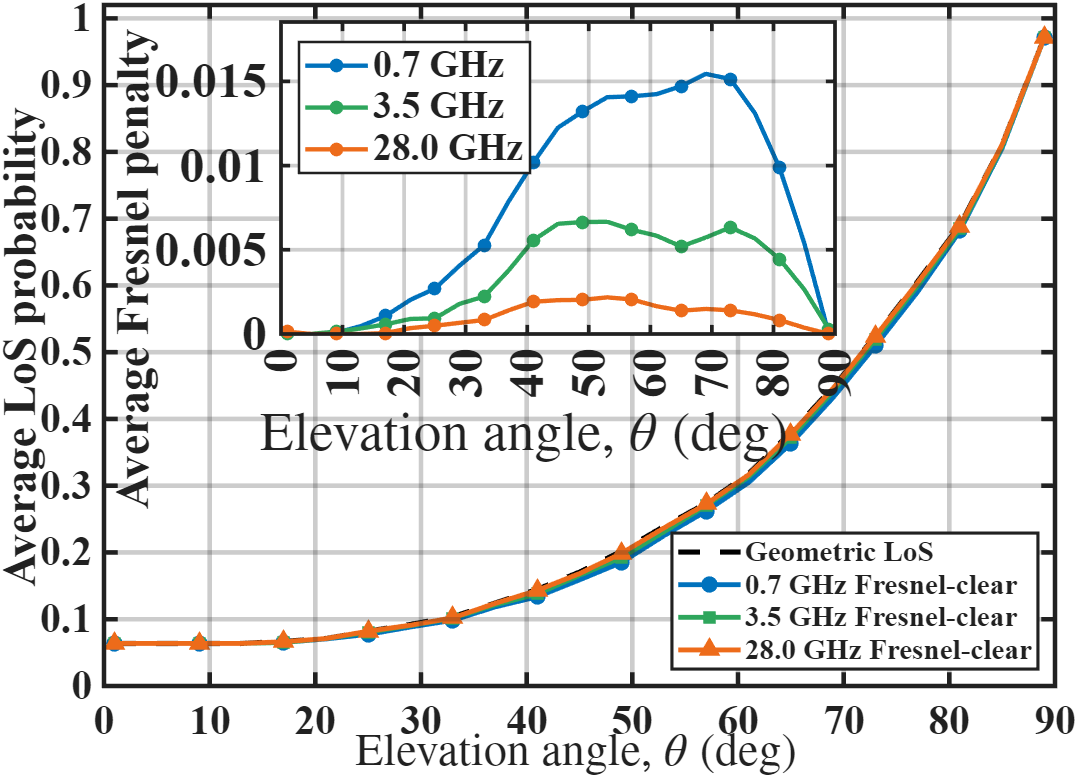}
        \label{fig:plos_hr}
    }
    \caption{Geometric and frequency-dependent Fresnel-clear $P_{\mathrm{LoS}}$.}
    \label{fresnelPen}
    \vspace{-.3cm
    }
\end{figure}

Fig.~\ref{fresnelPen} shows that geometric LoS consistently overestimates propagation clearance. The penalty is largest at $0.7$~GHz because its longer wavelength produces the widest Fresnel zone. The maximum penalties in urban environments are approximately $0.049$, $0.022$, and $0.008$ at $0.7$, $3.5$, and $28$~GHz, respectively, whereas the corresponding values in high-rise environments decrease to approximately $0.015$, $0.007$, and $0.002$. This difference is consistent with the denser urban layout creating more near-miss links, whereas taller high-rise buildings block more links geometrically. The mismatch peaks at intermediate elevation angles, since low-angle paths are commonly blocked geometrically, whereas high-angle paths clear both the direct ray and the required Fresnel region.  This penalty mostly affects near-miss links where the main geometric ray barely clears a building, but its surrounding Fresnel zone remains obstructed, as shown in Fig.~\ref{fig1}(b).


\begin{figure}[!t]
    \centering
    \includegraphics[width=\columnwidth]{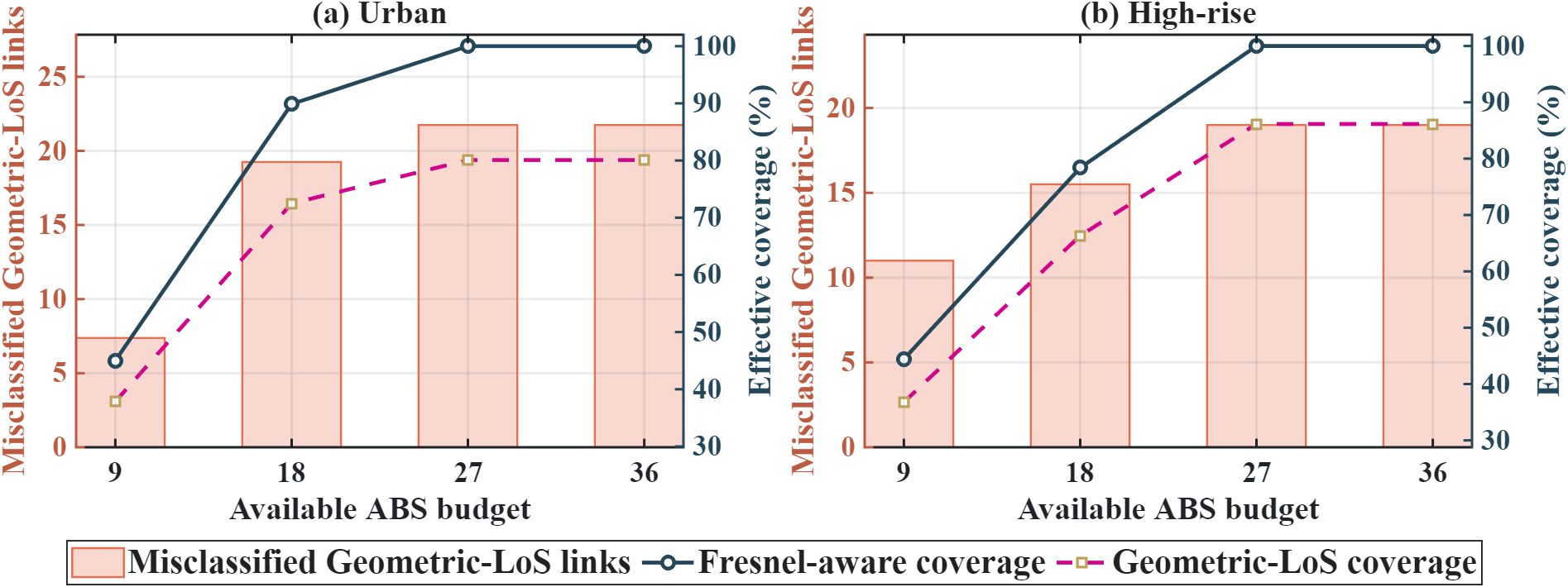}
    \caption{Geometric-LoS misassignments and resulting coverage at $R^{\mathrm{req}}=30$~Mbps under different available-ABS budgets.}
    \label{losCov}
    \vspace{-.3cm}
\end{figure}

Fig.~\ref{losCov} demonstrates the resulting network-level impact. In urban environments, the mean number of geometrically selected but Fresnel-obstructed associations increases from approximately $7.4$ with $9$ available ABSs to $21.8$ with $27$ or $36$ ABSs. In contrast, in high-rise, it increases from approximately $11$ to $19$. At a budget of $27$ ABSs, Fresnel-aware orchestration achieves full coverage in both environments. In contrast, geometric-link orchestration provides only $80.1\%$ coverage in urban and $86.2\%$ in high-rise, corresponding to relative coverage losses of $19.9\%$ and $13.8\%$, respectively, compared with Fresnel-aware orchestration.

The coverage loss can substantially exceed the number of misclassified links because a link-state error can alter the deployment itself. A waypoint selected based on optimistic geometric LoS may appear capable of serving several users. If these links are later classified as NLoS, the affected users may require additional resources or become infeasible to serve, while the limited fleet budget may have excluded an alternative waypoint that could serve them. This creates a cascading effect, altering subsequent waypoint, association, and band-selection decisions beyond the initially misclassified links. This effect is particularly important in predictive deployment. Post-deployment measurements can refine associations among dispatched ABSs, but they cannot recover a more suitable candidate waypoint that was never occupied.


\section{Frequency-Aware Green Orchestration}
\label{sec5}
FAGO uses the Fresnel-aware link table from Section~\ref{sec3} to jointly select \textit{i)} occupied candidate locations, \textit{ii)} user associations, and \textit{iii)} serving bands. Fresnel-obstructed links remain eligible whenever their NLoS channel satisfies the feasibility condition $a_{kmf}=1$.

\subsection{Orchestration Problem} 
Let $z_m\in\{0,1\}$ indicate whether candidate location $m$ is occupied, and let $b_{kmf}\in\{0,1\}$ indicate whether user $k$ is associated with location $m$ on band $f$. Following the standard decomposition of UAV energy into propulsion and communication components~\cite{zeng2019energy}, the network energy over an evaluation interval of duration $T$ is

{\small
\begin{equation}
E_{\mathrm{net}}(\mathbf z,\mathbf b)
=
T
\left[
\sum_{m\in\mathcal M}z_mP^{\mathrm{act}}
+
\sum_{k\in\mathcal K}
\sum_{m\in\mathcal M}
\sum_{f\in\mathcal F}
b_{kmf}P_{kmf}^{\mathrm{comm}}
\right].
\label{eq:network_energy}
\end{equation}
}

The two terms represent fixed airborne activation and resource-weighted communication energy, respectively. Locations with $z_m=0$ remain unoccupied, consuming no airborne energy. We adopt the coverage-first lexicographic objective

\begin{equation}
\underset{\mathbf z,\mathbf b,\mathbf s}
{\operatorname{lex\,max}}
\left(
\sum_{k\in\mathcal K}s_k,
-
E_{\mathrm{net}}(\mathbf z,\mathbf b)
\right),
\label{eq:orchestration_objective}
\end{equation}
which explicitly minimizes hovering and communication energy among maximum-coverage solutions, motivating the green orchestration objective. The decisions satisfy
\begin{subequations}
\label{eq:orchestration_constraints}
\begin{align}
s_k
&=
\sum_{m\in\mathcal M}
\sum_{f\in\mathcal F}
b_{kmf},
&&\forall k\in\mathcal K,
\label{eq:served_constraint}
\\
b_{kmf}
&\leq a_{kmf},
\qquad
b_{kmf}\leq z_m,
&&\forall k,m,f,
\label{eq:feasible_active_constraint}
\\
\sum_{k\in\mathcal K}
\sum_{f\in\mathcal F}
b_{kmf}
&\leq U_m^{\max}z_m,
&&\forall m,
\label{eq:abs_user_capacity}
\\
\sum_{k\in\mathcal K}
\rho_{kmf}b_{kmf}
&\leq z_m,
&&\forall m,f,
\label{eq:abs_band_resource}
\\
\sum_{m\in\mathcal M}z_m
&\leq M_{\max},
\label{eq:fleet_budget}
\\
z_m,\;b_{kmf},\;s_k
&\in\{0,1\}.
\label{eq:orchestration_binary}
\end{align}
\end{subequations}

Constraint~\eqref{eq:served_constraint} defines the served-user indicator and limits each user to one ABS--band association. Constraint~\eqref{eq:feasible_active_constraint} enforces link feasibility and ABS activation, while \eqref{eq:abs_user_capacity} and \eqref{eq:abs_band_resource} constrain user capacity and band resources per ABS, respectively. Constraint~\eqref{eq:fleet_budget} is omitted if no fleet limit applies. To handle the rapid combinatorial growth of these coupled decisions, we propose FAGO—a scalable coverage-first greedy algorithm using lexicographic selection rules.



\subsection{Frequency-Aware Green Orchestration (FAGO)}

The proposed FAGO algorithm operates iteratively, as summarized in Algorithm~\ref{fagoAlgo}. At each iteration, every candidate deployment location constructs a tentative service bundle containing the uncovered users it can admit, the selected band of each user, and the resources required by those assignments. FAGO then commits the highest-scoring bundle. The procedure consists of three
steps.

\subsubsection{Step 1: Prioritize Users with Few Alternatives}

To avoid leaving difficult users uncovered, FAGO assigns larger priority to users having fewer feasible ABS--band alternatives:
\begin{equation}
n_k
=
\sum_{m\in\mathcal M}
\sum_{f\in\mathcal F}
a_{kmf},
\qquad
\omega_k
=
\begin{cases}
1/n_k, & n_k>0,\\
0,     & n_k=0,
\end{cases}
\label{eq:hard_user_weight}
\end{equation}
where a larger $\omega_k$ therefore identifies a user with fewer feasible service options.

\subsubsection{Step 2: Construct a Service Bundle for Each ABS}

Let $\mathcal K^{\mathrm{rem}}\subseteq\mathcal K$ denote the currently uncovered users, and let $\varphi_{mf}\in[0,1]$ denote the committed resource usage of ABS--band pair $(m,f)$. For candidate location $m$, FAGO initializes an empty tentative bundle $\mathcal S_m$ and trial resource usage
$\widehat{\varphi}_{mf}^{(m)}\leftarrow\varphi_{mf}$.
For each user $k\in\mathcal K^{\mathrm{rem}}\setminus\mathcal S_m$, the currently available bands are
\begin{equation}
\mathcal F_{km}^{\mathrm{av}}
=
\left\{
f\in\mathcal F:
a_{kmf}=1,\;
\rho_{kmf}
\leq
1-\widehat{\varphi}_{mf}^{(m)}
\right\}.
\label{eq:available_band_set}
\end{equation}
The eligible-user set for candidate location $m$ is
\begin{equation}
\mathcal E_m
=
\left\{
k\in\mathcal K^{\mathrm{rem}}\setminus\mathcal S_m:
\mathcal F_{km}^{\mathrm{av}}\neq\emptyset
\right\}.
\label{eq:eligible_user_set}
\end{equation}

For each $k\in\mathcal E_m$, FAGO selects the band with the lowest communication-power cost:
\begin{equation}
f_{km}^{\star}
=
\arg\min_{f\in\mathcal F_{km}^{\mathrm{av}}}
P_{kmf}^{\mathrm{comm}}.
\label{eq:selected_user_band}
\end{equation}

This band selection is user specific, accounting for link feasibility, frequency-dependent propagation, and currently available band resources. FAGO selects the next user from $\mathcal E_m$ according to

{\small
\begin{equation}
\widetilde{k}_m
=
\underset{k\in\mathcal E_m}
{\operatorname{arg\,lex\,max}}
\left(
\omega_k,\,
\frac{C_{kmf_{km}^{\star}}^{\max}}
     {R_k^{\mathrm{req}}},
\,
\Gamma_{kmf_{km}^{\star}}^{\max}-\Gamma_{\min},
\,
-P_{kmf_{km}^{\star}}^{\mathrm{comm}}
\right).
\label{eq:user_priority}
\end{equation}
}
Thus, FAGO first prioritizes users with fewer feasible
alternatives, followed by larger rate and SNR margins and lower communication-power cost. The selected user $\widetilde{k}_m$ is added to $\mathcal S_m$, and the corresponding trial resource is updated as
\begin{equation}
\widehat{\varphi}_{
m f_{\widetilde{k}_m m}^{\star}}^{(m)}
\leftarrow
\widehat{\varphi}_{
m f_{\widetilde{k}_m m}^{\star}}^{(m)}
+
\rho_{
\widetilde{k}_m m f_{\widetilde{k}_m m}^{\star}}.
\label{eq:trial_resource_update}
\end{equation}

The procedure repeats until the committed and tentative assignments reach $U_m^{\max}$ or no additional uncovered user can be admitted without violating a per-band resource budget.

\subsubsection{Step 3: Select the Best ABS Bundle}

For each nonempty candidate bundle $\mathcal S_m$, define the new-user gain $g_m=|\mathcal S_m|$ and the difficult-user gain $w_m=\sum_{k\in\mathcal S_m}\omega_k$. The average normalized rate and SNR margins are

{
\footnotesize
\begin{align}
\overline R_m
&=
\frac{1}{|\mathcal S_m|}
\sum_{k\in\mathcal S_m}
\frac{C_{kmf_{km}^{\star}}^{\max}}{R_k^{\mathrm{req}}},
\overline\Gamma_m =
\frac{1}{|\mathcal S_m|}
\sum_{k\in\mathcal S_m}
\left(
\Gamma_{kmf_{km}^{\star}}^{\max}
-\Gamma_{\min}
\right).
\label{eq:bundle_link_margins}
\end{align}
}

The marginal power cost of bundle $\mathcal S_m$ is
\begin{equation}
P_m^{\mathrm{marg}}
=
(1-z_m)P^{\mathrm{act}}
+
\sum_{k\in\mathcal S_m}
P_{kmf_{km}^{\star}}^{\mathrm{comm}}.
\label{eq:marginal_bundle_power}
\end{equation}
The activation cost applies only when location $m$ has not already been selected. Therefore, admitting additional users to an active ABS avoids deploying another platform and paying its fixed hovering and payload-power cost. Because the operating interval $T$ is common to all candidates, ranking bundles by marginal power is equivalent to ranking them by marginal energy. Among the nonempty candidate bundles, FAGO selects
\begin{equation}
m^{\star}
=
\underset{m:\mathcal S_m\neq\emptyset}
{\operatorname{arg\,lex\,max}}
\left(
g_m,\,
w_m,\,
\overline R_m,\,
\overline\Gamma_m,\,
-P_m^{\mathrm{marg}}
\right).
\label{eq:fago_score}
\end{equation}

Therefore, FAGO first maximizes the number of newly covered users, then favors bundles containing users with fewer alternatives, followed by larger rate and SNR margins and lower marginal power.

The bundle selected by \eqref{eq:fago_score} is committed. Its location is activated if unoccupied, its user--band assignments are recorded, and the corresponding resource usage is updated. The procedure repeats until no candidate bundle can admit another user, as summarized in Algorithm~\ref{fagoAlgo}.



Let $I$ denote the number of successful greedy iterations. Since every successful iteration serves at least one previously uncovered user, $I\leq|\mathcal K|$. With $U^{\max}=\max_m U_m^{\max}$, the worst-case orchestration complexity is $\mathcal O
\left(
I|\mathcal M|U^{\max}|\mathcal K||\mathcal F|
\right),$ while the link-table memory requirement is
$\mathcal O(|\mathcal K||\mathcal M||\mathcal F|)$.

\begin{algorithm}[!t]
\caption{Frequency-Aware Green Orchestration (FAGO)}
\label{fagoAlgo}
\footnotesize
\begin{algorithmic}[1]

\Require Link table $\{a_{kmf},\rho_{kmf},C_{kmf}^{\max},\Gamma_{kmf}^{\max},P_{kmf}^{\mathrm{comm}}\}$, capacities $U_m^{\max}$, budget $M_{\max}$
\Ensure Deployment $\{z_m\}$ and associations $\{b_{kmf}\}$

\State $M_{\max}\!\leftarrow\!|\mathcal M|$ if unconstrained; \ $\mathcal K^{\mathrm{rem}}\!\leftarrow\!\mathcal K$; \ $z_m,b_{kmf},\varphi_{mf}\!\leftarrow\!0$
\State Compute hard-user weights $\omega_k$ via \eqref{eq:hard_user_weight}

\While{$\mathcal K^{\mathrm{rem}}\neq\emptyset$}
    \State $\mathcal M^{+}\leftarrow\emptyset$
    \ForAll{$m\in\mathcal M$ with $z_m=1$ or $\sum_j z_j<M_{\max}$}
        \State $\mathcal S_m\leftarrow\emptyset$; \ $\widehat{\varphi}_{mf}^{(m)}\leftarrow\varphi_{mf},\ \forall f$
        \While{$\sum_{k,f}b_{kmf}+|\mathcal S_m|<U_m^{\max}$}
            \State Form $\mathcal E_m$: users in $\mathcal K^{\mathrm{rem}}\setminus\mathcal S_m$ with an available band \eqref{eq:available_band_set}--\eqref{eq:eligible_user_set}
            \If{$\mathcal E_m=\emptyset$} \textbf{break} \EndIf
            \State Assign each $k\in\mathcal E_m$ its lowest-power band $f_{km}^{\star}$ \eqref{eq:selected_user_band}
            \State Select $\widetilde{k}_m\!\leftarrow\!\arg\mathrm{lex\,max}_{k\in\mathcal E_m}$ of \eqref{eq:user_priority}; \ $\mathcal S_m\leftarrow\mathcal S_m\cup\{\widetilde{k}_m\}$; update $\widehat{\varphi}_{mf}^{(m)}$ via \eqref{eq:trial_resource_update}
        \EndWhile
        \If{$\mathcal S_m\neq\emptyset$}
            \State Compute $g_m,w_m,\overline R_m,\overline\Gamma_m$ \eqref{eq:bundle_link_margins} and $P_m^{\mathrm{marg}}$ \eqref{eq:marginal_bundle_power}; \ $\mathcal M^{+}\leftarrow\mathcal M^{+}\cup\{m\}$
        \EndIf
    \EndFor
    \If{$\mathcal M^{+}=\emptyset$} \textbf{break} \EndIf
    \State Select $m^{\star}\!\leftarrow\!\arg\mathrm{lex\,max}_{m\in\mathcal M^{+}}$ of \eqref{eq:fago_score}
    \State $b_{k m^{\star} f_{k m^{\star}}^{\star}}\leftarrow1,\ \forall k\in\mathcal S_{m^{\star}}$; \ $z_{m^{\star}}\leftarrow1$; \ $\varphi_{m^{\star}f}\leftarrow\widehat{\varphi}_{m^{\star}f}^{(m^{\star})},\ \forall f$
    \State $\mathcal K^{\mathrm{rem}}\leftarrow\mathcal K^{\mathrm{rem}}\setminus\mathcal S_{m^{\star}}$
\EndWhile

\State \Return $\{z_m\}$ and $\{b_{kmf}\}$

\end{algorithmic}
\end{algorithm}

\section{Performance Evaluation}
\label{sec6}

This section evaluates FAGO as a predictive deployment and orchestration framework. We develop a custom MATLAB simulator for $1~\mathrm{km}^{2}$ urban and high-rise environments that represent moderate and severe blockage, respectively. Each realization contains $1000$ outdoor users and a finite set of $36$ admissible three-dimensional waypoints, obtained from a $3\times3$ horizontal grid with $300$~m spacing and four altitude levels, $\mathcal H=\{100,150,200,300\}$~m. Distinct candidate waypoints have a minimum 3D separation of $50$~m. Each selected waypoint accommodates one stationary ABS serving up to $U_m^{\max}=50$ users; flight trajectories are outside the deployment-planning scope. The waypoint set is a planning abstraction that may incorporate deployment feasibility, safety, and airspace restrictions; unselected platforms remain grounded. Results are averaged over $N_{\mathrm{MC}}=80$ for each urban environment, with energy reflecting steady hovering-plus-communication power over interval $T$. Table~\ref{simParam} lists the simulation parameters.

We adapt existing placement- and energy-oriented methods to multi-band deployment. The Alzenad-based baseline extends single-ABS placement to sequential waypoint selection, retaining its coverage-first, minimum-power principle~\cite{alzenad2017placement}. The Improved Multi-objective Grey Wolf Optimizer (ImMOGWO) baseline replaces continuous positioning with waypoint-subset selection, retaining clustering-guided initialization and population-based multi-objective search~\cite{zhu2024multiobjective}. Both adaptations use the same users, waypoints, Fresnel-aware link table, rate and SNR requirements, capacity and resource constraints, fleet budget, and energy model as FAGO. Additional comparisons include \emph{single-band Fresnel} (FAGO restricted to $3.5$~GHz), \emph{SNR-greedy} (prioritizing feasible high-SNR associations), and \emph{Capacity-Aware Weighted Coverage (CA-WC)} (iteratively maximizing weighted feasible-user gain under capacity and resource constraints).

All methods use the same users, city realizations, candidate waypoints, and rate requirements; performance differences therefore arise from their orchestration decisions. We report the steady operating energy per delivered target Mbit as $E_{\mathrm{tar}} = \frac{E_{\mathrm{net}}} {N_{\mathrm{served}}R^{\mathrm{req}}T}$, with the denominator expressed in Mbit. Since the normalization depends on both the target rate and the number of served users, \(E_{\mathrm{tar}}\) is interpreted jointly with coverage and the active-ABS count.


\begin{table}[!t]
\centering
\caption{Simulation parameters
\cite{zeng2019energy,ITU,Samorzewski_2023,farre20235g}. Notations are defined in Sections~\ref{sec3}--\ref{sec5}}
\label{simParam}
\scriptsize
\setlength{\tabcolsep}{2.5pt}
\renewcommand{\arraystretch}{1.10}
\begin{tabular}{|c|c|c|c|}
\hline
\textbf{Parameter} & \textbf{Value} &
\textbf{Parameter} & \textbf{Value}
\\
\hline

$L$
& $1000$ m
&
$|\mathcal K|$
& $1000$
\\ \hline

$(\alpha,\beta,\gamma)_{\mathrm U}$
& $(0.3,500,15)$
&
$(\alpha,\beta,\gamma)_{\mathrm H}$
& $(0.5,300,50)$
\\ \hline

$|\mathcal M|$
& $36$
&
$\Delta_{\mathrm{ABS}}$
& $300$ m
\\ \hline

$\mathcal H$
& $\{100,150,200,300\}$ m
&
$h_{\mathrm U}$
& $1.5$ m
\\ \hline

$\mathcal F$
& $\{0.7,3.5,28\}$ GHz
&
$\{B_f\}_{f\in\mathcal F}$
& $\{20,100,200\}$ MHz
\\ \hline

$R^{\mathrm{req}}$
& $\{20,30,40,50\}$ Mbps
&
$f_{\mathrm{SB}}$
& $3.5$ GHz
\\ \hline

$M_{\max}$
& $\{9,18,27,36\}$
&
$U_m^{\max}$
& $50$
\\ \hline

$P_{\max}^{\mathrm{tx}}$
& $30$ dBm
&
$(G_{\mathrm t},G_{\mathrm r})$
& $(5,2)$ dBi
\\ \hline

$\Gamma_{\min}$
& $5$ dB
&
$\kappa$
& $0.6$
\\ \hline

$(P_0,P_i)$
& $(79.86,88.63)$ W
&
$P_{\mathrm c}$
& $15$ W
\\ \hline

$T$
& $3$ s
&
$\eta_{\mathrm{PA}}$
& $0.35$
\\ \hline

\end{tabular}
\end{table}

\begin{figure}[!t]
    \centering
    \includegraphics[width=.8\linewidth]{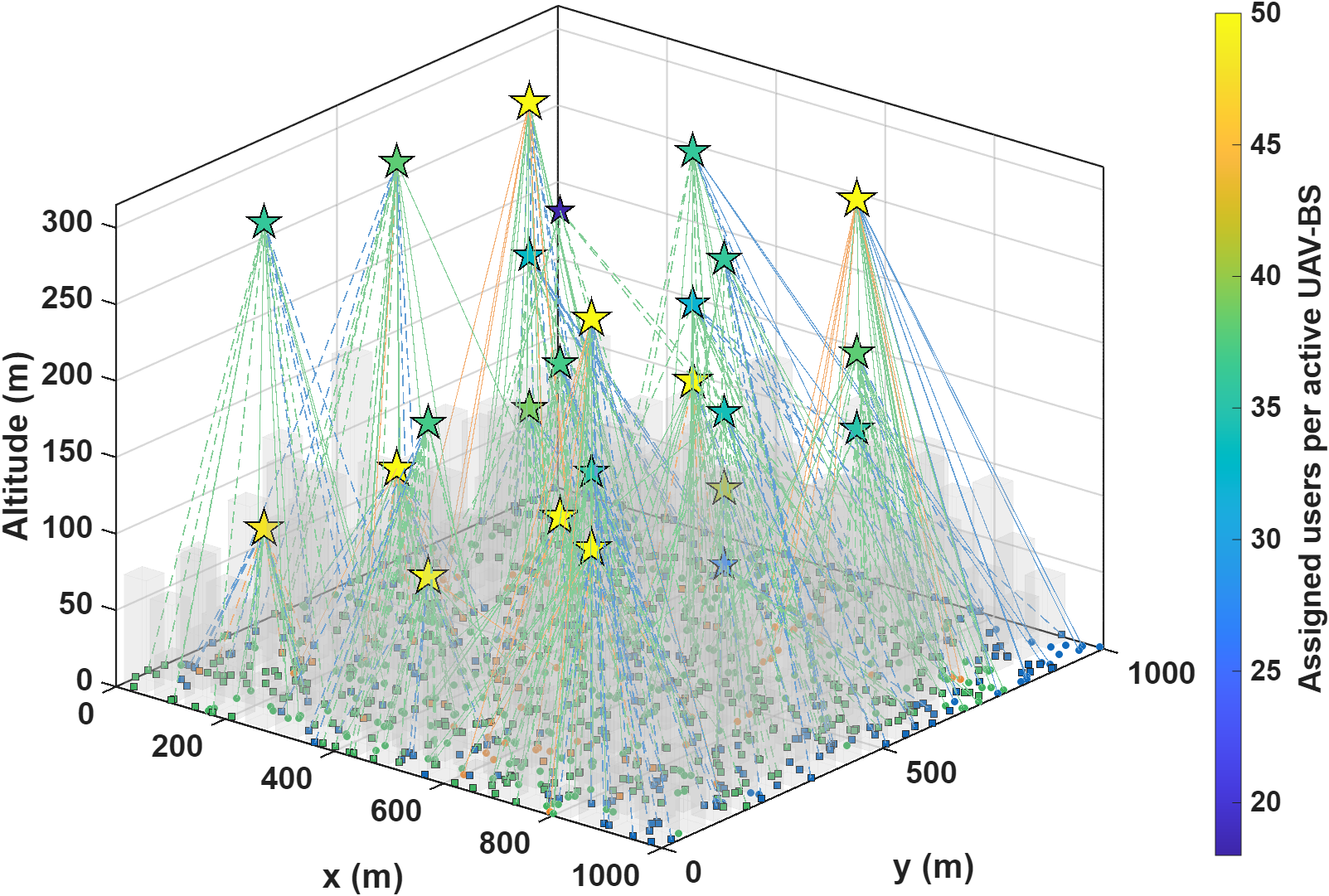}
    \caption{Representative FAGO deployment. Blue, green, and orange links denote $0.7$, $3.5$, and $28$~GHz; solid (dashed) links mark Fresnel-clear LoS (feasible NLoS), while ABS color shows user load.}
    \label{allocatedSce}
    \vspace{-.3cm}
\end{figure}

\subsection{Frequency Allocation and Multi-Band Coverage}

\begin{figure}[!t]
    \centering
    \includegraphics[width=.85\linewidth]{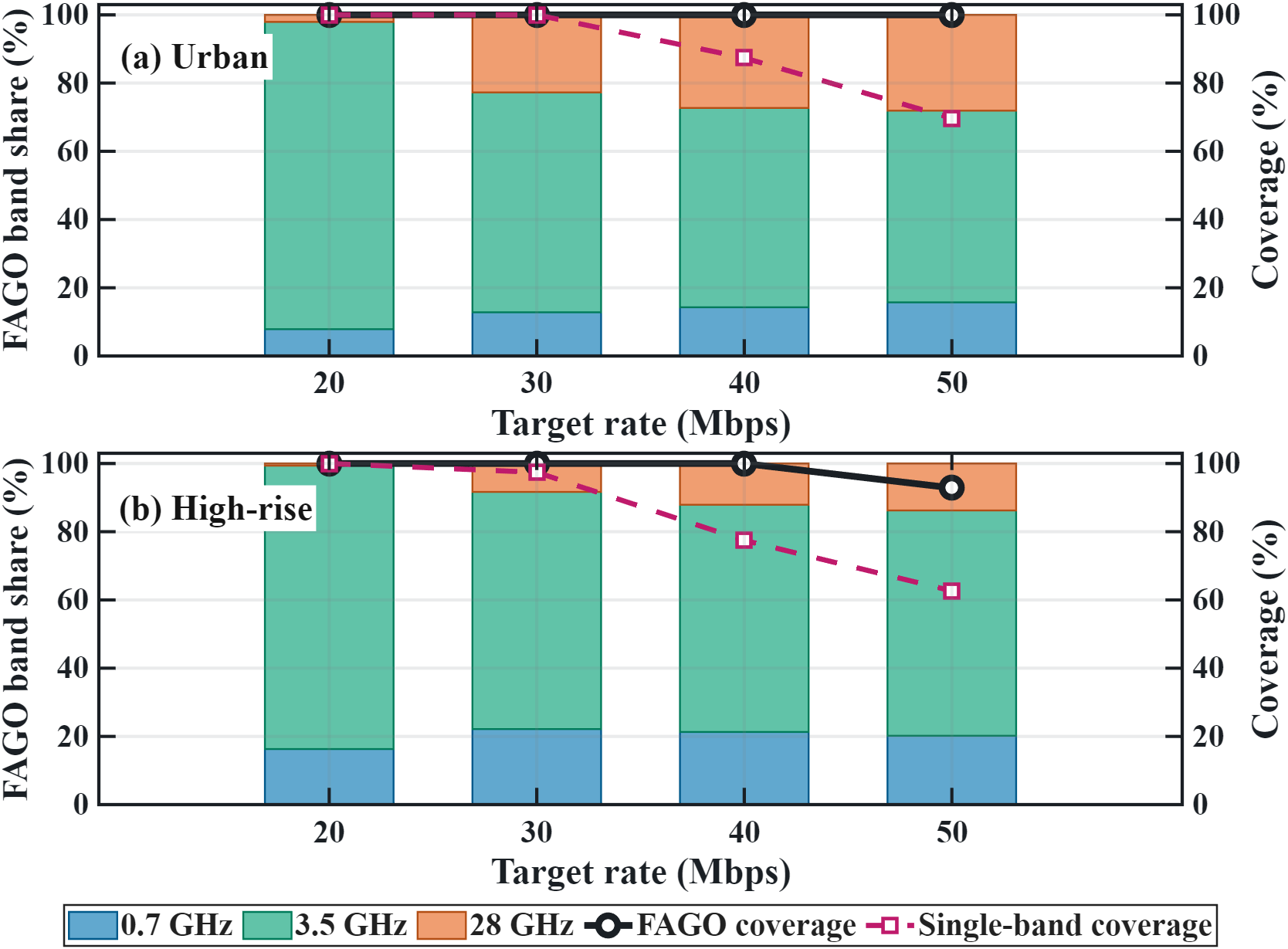}
    \caption{FAGO band allocation and coverage versus target rate. Bars show band shares; curves compare multi-band and single-band operation.}
    \label{bandCov}
\end{figure}

Fig.~\ref{allocatedSce} illustrates a representative FAGO deployment in which only selected waypoints are activated. Fig.~\ref{bandCov} presents a single-band ($3.5$~GHz) ablation of FAGO to isolate frequency diversity gains, while Table~\ref{tab:main_results} (Panel~B) compares competing multi-band methods.


At $20$~Mbps, $3.5$~GHz serves most users because its bandwidth is sufficient and its propagation is more reliable than at $28$~GHz. As $R^{\mathrm{req}}$ increases, FAGO assigns more suitable users to $28$ GHz to exploit its larger bandwidth. In urban areas, the $28$~GHz share consequently increases from only a few percent at $20$ Mbps to approximately $28\%$ at $50$ Mbps. The $0.7$~GHz band continues to support users with weak higher-band connectivity. In high-rise, stronger blockage restricts feasible $28$~GHz associations, causing FAGO to rely more heavily on the $0.7$ and $3.5$~GHz bands. Thus, the widest band is selected when its bandwidth advantage compensates for its higher path loss and blockage-related limitations.


This adaptive band selection substantially improves coverage at higher target rates. In urban environments, multi-band FAGO maintains $100\%$ coverage throughout the $20$--$50$-Mbps sweep, whereas the single-band coverage falls to $\approx 69\%$ at $50$ Mbps. FAGO therefore provides $\approx 45\%$ higher coverage than the single-band method. In high-rise, FAGO maintains full coverage up to $40$ Mbps and achieves $92.85\%$ at $50$ Mbps, compared with approximately $63\%$ under single-band operation, corresponding to about $47\%$ higher coverage. These results isolate the benefit of frequency diversity within the proposed orchestration framework. Fresnel-aware link prediction alone is insufficient when all users compete for one spectrum layer. The additional gain arises from redistributing users across frequency-dependent resource layers before any individual ABS--band budget becomes saturated.

\subsection{Coverage--Energy Tradeoff under Fixed Fleet Budgets}

\begin{figure}[!t]
    \centering
    \includegraphics[width=\columnwidth]{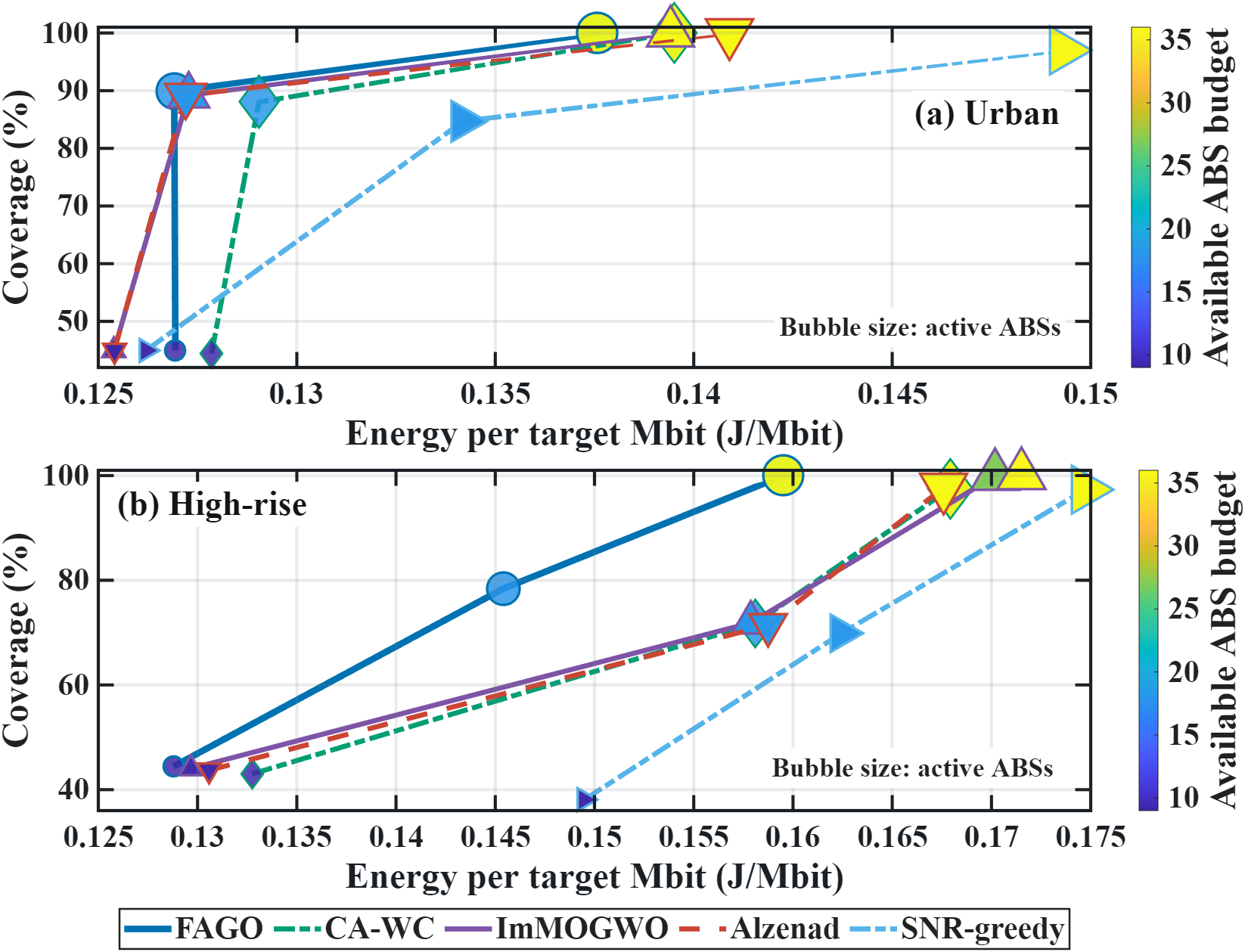}
    \caption{Coverage--energy tradeoff under fixed ABS budgets. Bubble size shows active ABSs; color shows the budget.}
    \label{uavBudget}
\end{figure}

Fig.~\ref{uavBudget} evaluates all methods under identical fleet budgets $M_{\max}\in\{9,18,27,36\}$, separating orchestration quality from infrastructure availability. For example, $M_{\max}=9$ allows each method to occupy up to nine candidate locations out of $36$, without forcing all nine to be used.

With only nine available ABSs, all methods are deployment-limited, achieving at most about $45\%$ coverage in urban areas. The largest gain occurs from $M_{\max}=9$ to $18$, as additional spatially separated user groups become reachable. At $M_{\max}=18$, FAGO achieves $89.88\%$ coverage in urban and $78.38\%$ in high-rise; in high-rise, this is about $9.1\%$ above the strongest competing result while using approximately $7.9\%$ less energy per delivered target Mbit than the lowest-energy competitor.

At $M_{\max}=27$, FAGO reaches full coverage in both environments using only $21.75$ active ABSs on average in urban and $25.25$ in high-rise. Since each ABS can serve at most $U_m^{\max}=50$ users, the theoretical capacity lower bound is
$\lceil K/U_m^{\max}\rceil=\lceil1000/50\rceil=20$ ABSs; thus, the urban operating point is close to this minimum. Increasing the budget to $36$ does not change the selected deployment, confirming that $M_{\max}$ is an upper bound rather than an activation target. Additional ABSs would increase hovering and communication energy without improving coverage. As summarized in Table~\ref{tab:main_results}, the benefits become more pronounced in the high-rise environment, particularly under tight ABS budgets and high target-rate requirements.

\input{BigTable}

\subsection{Self-Selected Sustainable Operating Point}

\begin{figure}[!t]
    \centering
    \includegraphics[width=\columnwidth]{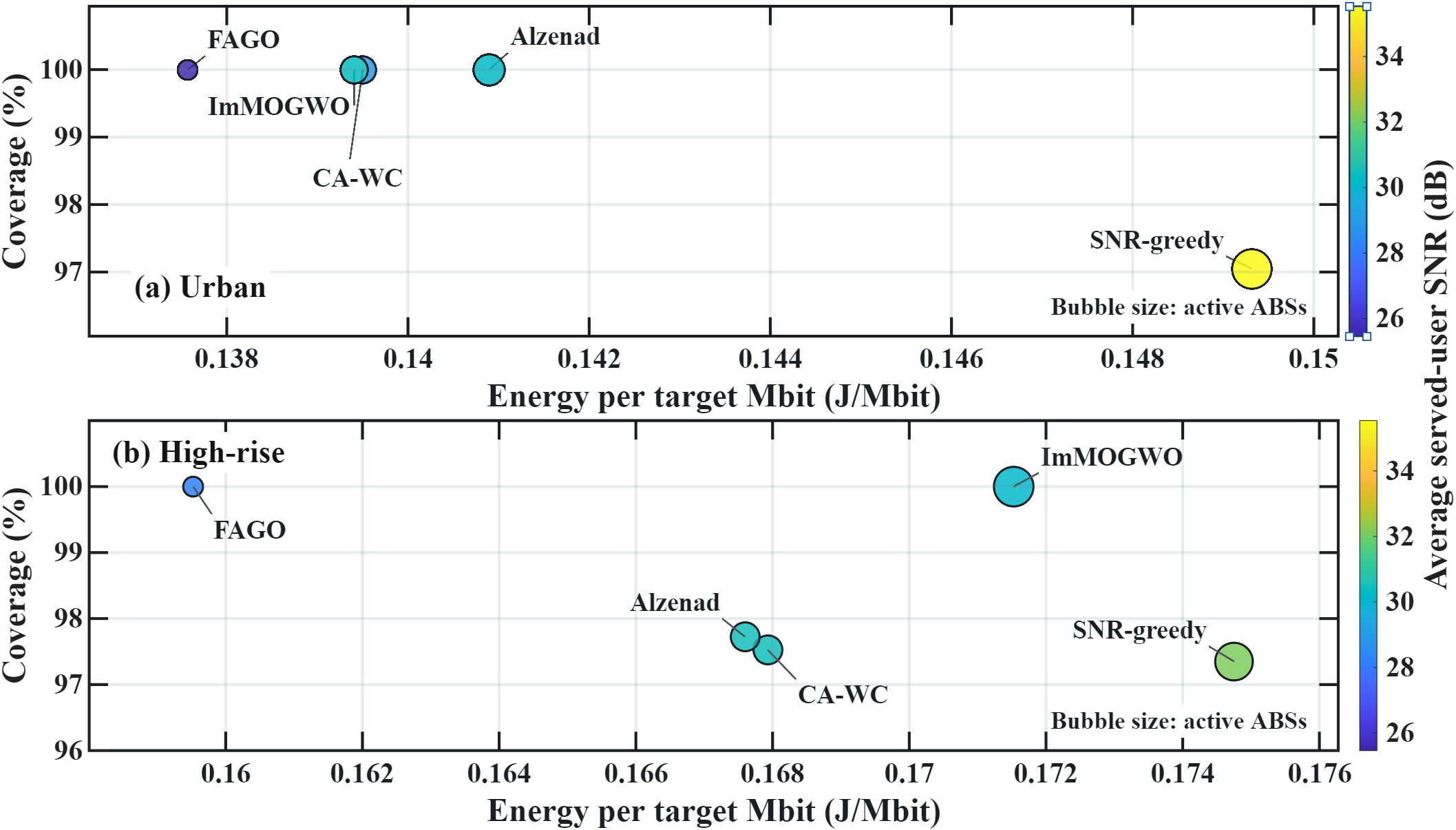}
    \caption{Self-selected operating points at $R^{\mathrm{req}}=30$ Mbps. Bubble size shows active ABSs; color shows average SNR.}
    \label{selfSelected}
    \vspace{-.5cm}
\end{figure}

The fixed-budget experiment ensures a fair comparison, whereas an operational controller may stop deploying platforms when further activation is unnecessary. Therefore, Fig.~\ref{selfSelected}  removes the externally imposed budget and allows each method to determine its own number of occupied aerial locations, revealing its natural steady coverage--energy operating point. FAGO achieves $100\%$ coverage in both environments while keeping $14.25$ platforms grounded in urban areas and $10.75$ in high-rise environments.

ImMOGWO also achieves full coverage in both environments, but FAGO reduces energy per delivered target Mbit by $1.3\%$ in urban and $7.0\%$ in high-rise while using $1.7\%$ and $7.3\%$ fewer active ABSs, respectively. The advantage is more noticeable relative to the Fresnel-aware single-band configuration, with energy reductions of $29.1\%$ (urban) and $30.5\%$ (high-rise) while requiring $30.4\%$ and $29.9\%$ fewer active ABSs, respectively. In high-rise, FAGO also restores full coverage, increasing it from $97.40\%$ to $100\%$.

Despite these benefits, FAGO may exhibit a slightly lower average SNR than methods that directly prioritize the strongest links. This behavior is expected because FAGO treats SNR as a feasibility requirement rather than the primary optimization criterion. Once the rate and SNR constraints are satisfied, it favors associations that reuse the remaining resources of already occupied ABSs and avoid the fixed power cost of another airborne platform. The resulting SNR satisfies the required threshold, ensuring reliable service.

FAGO has a runtime comparable to other greedy multi-band methods under the common MATLAB implementation and is substantially faster than the adapted ImMOGWO baseline, reducing the mean runtime by $79.5\%$ in urban and $74.7\%$ in high-rise environments. Evaluating multi-band bundles makes it slightly slower than SNR-greedy, but direct bundle construction remains far faster than population-based search. Complete self-selected results are reported in Table~\ref{tab:main_results}, Panel~C.

\subsection{Rate Robustness under FAGO-Matched Fleet Budgets}

The final experiment increases $R^{\mathrm{req}}$ from $20$ to $50$~Mbps. At each rate and realization, FAGO first determines an active-ABS budget; the competing multi-band methods are then evaluated under the same upper bound. This experiment therefore compares the effectiveness of association and waypoint selection under an identical available-fleet budget, rather than comparing independently selected fleet sizes. As reported in Table~\ref{tab:main_results}, Panel~B, FAGO maintains $100\%$ urban coverage throughout the sweep. At $50$ Mbps in high-rise, it achieves $92.85\%$ coverage, compared with $82.53\%$ for the strongest competing method, corresponding to approximately $12.5\%$ higher coverage. FAGO also consumes $0.1472$ J/Mbit, approximately $10.6\%$ less than the lowest-energy competing result of $0.1647$ J/Mbit. These gains arise from frequency-dependent association and resource allocation under the same FAGO-matched deployment budget.

\subsection{Small-Scale Exact Validation} 
To evaluate FAGO's coverage optimality and its secondary energy gap, we compare it with the exact lexicographic solution on reduced instances. The exact benchmark first maximizes the number of served users and then minimizes operating energy among all maximum-coverage solutions. It is implemented as a two-stage MILP and solved using \emph{intlinprog} solver from the Optimization Toolbox~\cite{mathworks_intlinprog}. We consider $K\!\in\!\{30,50,75,100\}$ users, $M\!\in\!\{6,9,12\}$ candidate waypoints, both environments, and 20 independent realizations. Exact optimization is used only for small-scale validation because its computational cost increases rapidly with the instance size, whereas the main experiments contain up to 1000 users and 36 candidate waypoints.

\begin{table}[t]
\centering
\caption{Validation against the exact lexicographic optimum.}
\label{tab:optimality}
\footnotesize
\setlength{\tabcolsep}{2.7pt}
\begin{tabular}{c c c c c c}
\hline
\textbf{$K$} &
\textbf{Certified} &
\textbf{Coverage} &
\textbf{Active ABSs} &
\textbf{Energy (J)} &
\textbf{Mean} \\
&
\textbf{Cases} &
\textbf{Match (\%)} &
\textbf{FAGO/Exact} &
\textbf{FAGO/Exact} &
\textbf{Speedup} \\
\hline
30  & 120 & 100 & 1.67/1.34 & 934.46/753.37    & $215.15\times$ \\
50  & 120 & 100 & 2.00/2.00 & 1126.13/1121.00 & $482.78\times$ \\
75  & 120 & 100 & 2.98/2.50 & 1676.24/1408.57 & $847.06\times$ \\
100 & 101 & 100 & 3.58/3.00 & 2024.66/1695.91 & $958.88\times$ \\
\hline
\end{tabular}
\end{table}

Table~\ref{tab:optimality} shows that FAGO recovers the exact maximum coverage in all $461$ certified instances while being $215\times$--$959\times$ faster. It does not always attain the secondary minimum-energy solution because the exact solver can globally reassign users and remove an additional ABS after maximum coverage is reached, whereas FAGO retains committed greedy assignments. The exact solver also fails to certify $19$ of the largest instances within the $300$~s limit.

\section{Conclusion}
\label{sec7}

FAGO integrates frequency-dependent Fresnel prediction with joint ABS deployment, association, and band selection. Geometry-only prediction overestimates coverage by up to $20$ percentage points, while multi-band operation improves coverage over single-band deployment by approximately $30$ percentage points at demanding rates. FAGO achieves full coverage at $30$~Mbps and matches exact maximum coverage in all $461$ certified reduced instances with $215\times$--$959\times$ speedups, although energy optimality is not guaranteed. Future work includes inter-ABS interference, heterogeneous rate requirements, map and localization uncertainties, graded Fresnel obstruction modeling, and validation using real city maps and experimental measurements. Measurement-driven learning could complement Fresnel-aware predictions by capturing unmodeled blockage and multipath effects.

\section*{Use of AI Disclosure}
OpenAI’s ChatGPT assisted with English refinement, LaTeX equation typesetting, and limited coding support. All AI-assisted content was reviewed and validated by the authors.

\clearpage

\balance
\bibliographystyle{IEEEtran}
\bibliography{refV1}

\end{document}

%% file: BigTable.tex

\definecolor{ProposedRow}{RGB}{228,242,232}
\newcommand{\cae}[3]{#1\,/\,#2\,/\,#3}
\newcommand{\best}[1]{\textbf{#1}}

\begin{table*}[!t]
\centering
\caption{Comprehensive comparison of the proposed method with baselines in Urban and High-rise environments. Panels A and B report $C/A/E$, denoting coverage (\%), active ABSs, and energy per target Mbit (J/Mbit). Panel C presents self-selected deployment.}
\label{tab:main_results}
\fontsize{6.8}{7.9}\selectfont
\setlength{\tabcolsep}{3.2pt}
\renewcommand{\arraystretch}{1.00}

\begin{tabular}{llcccc}
\multicolumn{6}{l}{\textbf{Panel A: Available-ABS-budget sweep at $R^{\mathrm{req}}=30$ Mbps; each entry is $C/A/E$.}} \\
\toprule
\textbf{Environment} &
\textbf{Method} &
\textbf{$M=9$} &
\textbf{$M=18$} &
\textbf{$M=27$} &
\textbf{$M=36$}
\\
\midrule

\rowcolor{ProposedRow}
\multirow{6}{*}{Urban}
& \textbf{Proposed}
& \cae{\best{45.00}}{9.00}{0.1269}
& \cae{\best{89.88}}{18.00}{\best{0.1269}}
& \cae{\best{100.00}}{\best{21.75}}{\best{0.1376}}
& \cae{\best{100.00}}{\best{21.75}}{\best{0.1376}}
\\

& ImMOGWO
& \cae{\best{45.00}}{9.00}{\best{0.1254}}
& \cae{89.19}{18.00}{0.1273}
& \cae{\best{100.00}}{22.13}{0.1394}
& \cae{\best{100.00}}{22.13}{0.1394}
\\

& Alzenad
& \cae{\best{45.00}}{9.00}{\best{0.1254}}
& \cae{89.20}{18.00}{0.1272}
& \cae{\best{100.00}}{22.38}{0.1409}
& \cae{\best{100.00}}{22.38}{0.1409}
\\

& CA-WC
& \cae{44.43}{9.00}{0.1279}
& \cae{88.03}{18.00}{0.1290}
& \cae{\best{100.00}}{22.13}{0.1395}
& \cae{\best{100.00}}{22.13}{0.1395}
\\

& SNR-greedy
& \cae{\best{45.00}}{9.00}{0.1262}
& \cae{84.74}{18.00}{0.1342}
& \cae{97.05}{23.00}{0.1493}
& \cae{97.05}{23.00}{0.1493}
\\

\midrule

\rowcolor{ProposedRow}
\multirow{6}{*}{High-rise}
& \textbf{Proposed}
& \cae{\best{44.43}}{9.00}{\best{0.1288}}
& \cae{\best{78.38}}{18.00}{\best{0.1454}}
& \cae{\best{100.00}}{\best{25.25}}{\best{0.1595}}
& \cae{\best{100.00}}{\best{25.25}}{\best{0.1595}}
\\

& ImMOGWO
& \cae{44.05}{9.00}{0.1297}
& \cae{71.85}{18.00}{0.1579}
& \cae{99.90}{27.00}{0.1702}
& \cae{\best{100.00}}{27.25}{0.1715}
\\

& Alzenad
& \cae{43.73}{9.00}{0.1306}
& \cae{71.45}{18.00}{0.1588}
& \cae{97.73}{26.00}{0.1676}
& \cae{97.73}{26.00}{0.1676}
\\

& CA-WC
& \cae{43.00}{9.00}{0.1327}
& \cae{71.75}{18.00}{0.1581}
& \cae{97.53}{26.00}{0.1679}
& \cae{97.53}{26.00}{0.1679}
\\

& SNR-greedy
& \cae{38.05}{9.00}{0.1495}
& \cae{69.85}{18.00}{0.1624}
& \cae{97.35}{27.00}{0.1748}
& \cae{97.35}{27.00}{0.1748}
\\

\bottomrule
\end{tabular}

\vspace{2.5pt}

\begin{tabular}{llcccc}
\multicolumn{6}{l}{\textbf{Panel B: Target-rate sweep; each entry is $C/A/E$.}} \\
\toprule
\textbf{Environment} &
\textbf{Method} &
\textbf{20 Mbps} &
\textbf{30 Mbps} &
\textbf{40 Mbps} &
\textbf{50 Mbps}
\\
\midrule

\rowcolor{ProposedRow}
\multirow{6}{*}{Urban}
& \textbf{Proposed}
& \cae{\best{100.00}}{20.50}{0.1918}
& \cae{\best{100.00}}{21.75}{0.1376}
& \cae{\best{100.00}}{24.38}{\best{0.1160}}
& \cae{\best{100.00}}{28.75}{\best{0.1097}}
\\

& ImMOGWO
& \cae{99.95}{20.50}{\best{0.1915}}
& \cae{\best{100.00}}{21.75}{\best{0.1371}}
& \cae{\best{100.00}}{24.38}{0.1162}
& \cae{99.40}{28.75}{0.1106}
\\

& Alzenad
& \cae{99.89}{20.50}{\best{0.1915}}
& \cae{\best{100.00}}{21.75}{\best{0.1371}}
& \cae{\best{100.00}}{24.38}{0.1162}
& \cae{99.13}{28.75}{0.1109}
\\

& CA-WC
& \cae{99.75}{20.50}{0.1921}
& \cae{99.71}{21.75}{0.1376}
& \cae{\best{100.00}}{24.38}{0.1162}
& \cae{99.14}{28.75}{0.1109}
\\

& SNR-greedy
& \cae{99.58}{20.50}{0.1938}
& \cae{93.23}{21.75}{0.1470}
& \cae{88.08}{24.38}{0.1313}
& \cae{88.55}{28.75}{0.1236}
\\

\midrule

\rowcolor{ProposedRow}
\multirow{6}{*}{High-rise}
& \textbf{Proposed}
& \cae{\best{100.00}}{20.50}{\best{0.1926}}
& \cae{\best{100.00}}{25.25}{\best{0.1595}}
& \cae{\best{100.00}}{32.75}{\best{0.1553}}
& \cae{\best{92.85}}{36.00}{\best{0.1472}}
\\

& ImMOGWO
& \cae{99.80}{20.50}{0.1928}
& \cae{95.55}{25.25}{0.1665}
& \cae{93.78}{32.75}{0.1650}
& \cae{82.53}{36.00}{0.1647}
\\

& Alzenad
& \cae{99.73}{20.50}{0.1928}
& \cae{95.48}{25.25}{0.1666}
& \cae{93.40}{32.75}{0.1657}
& \cae{82.53}{36.00}{0.1647}
\\

& CA-WC
& \cae{99.73}{20.50}{0.1930}
& \cae{95.45}{25.25}{0.1666}
& \cae{93.58}{32.75}{0.1654}
& \cae{82.53}{36.00}{0.1647}
\\

& SNR-greedy
& \cae{99.03}{20.50}{0.1953}
& \cae{93.13}{25.25}{0.1708}
& \cae{90.60}{32.75}{0.1708}
& \cae{81.50}{36.00}{0.1669}
\\

\bottomrule
\end{tabular}

\vspace{2.5pt}

\begin{tabular}{llcccccc}
\multicolumn{8}{l}{\textbf{Panel C: Self-selected deployment at $R^{\mathrm{req}}=30$ Mbps and $M_{\max}=36$.}} \\
\toprule
\textbf{Environment} &
\textbf{Method} &
\textbf{$C$ (\%)} &
\textbf{$A$} &
\textbf{$E$ (J/Mbit)} &
\textbf{$C_{\mathrm{L}}/C_{\mathrm{N}}$ (\%)} &
\textbf{$N_{0.7}/N_{3.5}/N_{28}$} &
\textbf{$t$ (s)}
\\
\midrule

\rowcolor{ProposedRow}
\multirow{6}{*}{Urban}
& \textbf{Proposed}
& \best{100.00}
& \best{21.75}
& \best{0.1376}
& 89.35/10.65
& 128.00/644.63/227.38
& 996.7
\\

& ImMOGWO
& \best{100.00}
& 22.13
& 0.1394
& 87.14/12.86
& 131.38/752.50/116.13
& 4870.6
\\

& Alzenad
& \best{100.00}
& 22.38
& 0.1409
& 87.86/12.14
& 125.63/755.75/118.63
& 1150.6
\\

& CA-WC
& \best{100.00}
& 22.13
& 0.1395
& 87.93/12.08
& 124.88/728.63/146.50
& 1098.2
\\

& SNR-greedy
& 97.05
& 23.00
& 0.1493
& 87.70/9.35
& 253.88/716.50/0.13
& 877.8
\\

& Single-band
& \best{100.00}
& 31.25
& 0.1941
& 90.43/9.58
& 0.00/1000.00/0.00
& \best{817.5}
\\

\midrule

\rowcolor{ProposedRow}
\multirow{6}{*}{High-rise}
& \textbf{Proposed}
& \best{100.00}
& \best{25.25}
& \best{0.1595}
& 35.63/64.38
& 221.50/695.25/83.25
& 1067.4
\\

& ImMOGWO
& \best{100.00}
& 27.25
& 0.1715
& 40.20/59.80
& 211.50/787.50/1.00
& 4214.5
\\

& Alzenad
& 97.73
& 26.00
& 0.1676
& 39.28/58.45
& 214.75/760.75/1.75
& 1060.5
\\

& CA-WC
& 97.53
& 26.00
& 0.1679
& 38.60/58.93
& 212.00/761.75/1.50
& 1068.2
\\

& SNR-greedy
& 97.35
& 27.00
& 0.1748
& 38.95/58.40
& 289.50/684.00/0.00
& 921.6
\\

& Single-band
& 97.40
& 36.00
& 0.2295
& 32.28/65.13
& 0.00/974.00/0.00
& \best{914.6}
\\

\bottomrule
\end{tabular}

\vspace{2pt}

\begin{minipage}{0.97\textwidth}
\scriptsize
\textit{Notation:}
$M$ is the available ABS budget, $A$ the mean active-ABS count, $C_{\mathrm L}/C_{\mathrm N}$ the Fresnel-clear LoS/feasible NLoS coverage, and $N_f$ the mean users served at $f\in\{0.7,3.5,28\}$ GHz. Bold indicates best or tied-best values; identical values are not bolded. Proposed rows are shaded
\end{minipage}
\vspace{-.5cm}
\end{table*}